\documentclass[%
 reprint, 
 amsmath,amssymb,
 aps, physrev,
]{revtex4-2}

\usepackage{graphicx}
\usepackage{dcolumn}
\usepackage{bm}
\usepackage{multirow}

\usepackage{xcolor}

\definecolor{revisionblue}{RGB}{36,86,154}
\definecolor{revisionteal}{RGB}{22,115,107}

\colorlet{revisioncolor}{revisionblue}

\newif\ifmarkedup

 \markedupfalse

\newcommand{\rev}[1]{%
    {\ifmarkedup\color{revisioncolor}\fi#1}%
}

\newenvironment{revision}
    {\par\begingroup\ifmarkedup\color{revisioncolor}\fi}
    {\par\endgroup}

\begin{document}

\preprint{APS/123-QED}

\title{\textbf{\rev{Resonantly driven spectral splitting and hysteretic control of toroidal diocotron orbits}} 
}%

\author{M. Sengupta}
\affiliation{Independent Researcher, Edmonton, AB T6M3B8, Canada
}%

\author{R. Ganesh}
\affiliation{
 Insitute for Plasma Research, HBNI, Gandhinagar, Gujarat 382428, India
}%


\date{\today}

\begin{abstract}
Non-neutral plasmas confined in toroidal traps exhibit a ubiquitous
$m\!=\!1$ diocotron mode, producing center-of-mass motion in the
poloidal plane. Although theory predicts a quiescent equilibrium
with vanishing center-of-mass motion, a practical dynamical pathway
toward this state remains elusive. \rev{Here, using axisymmetric
particle-in-cell simulations, we exploit the negative-energy
nature of the diocotron mode to control its orbital amplitude
through a near-resonant perturbation. The driven plasma develops
oscillating spiral orbits (OSOs), characterized by nonlinear
spectral splitting and periodic modulation of the orbital amplitude.
Interrupting the perturbation at selected phases retains the plasma
in distinct, freely evolving states---hysteretically selected
orbits (HSOs). Increasing the perturbation amplitude enables
access to progressively higher-energy HSOs, with radial and
axial orbital spans reduced by up to 61.9\% and 52.1\%,
respectively, and correspondingly lower characteristic orbital
frequencies.} Reapplication of the original perturbation
restores access to the OSO manifold, enabling controlled navigation
between different orbital energy states. These results establish
a mechanism for hysteretic control of a nonlinear collective
mode and provide a pathway toward a stationary center-of-mass
plasma in toroidal confinement.
\end{abstract}

\maketitle


\section{Introduction}

In non-neutral plasmas confined in toroidal magnetic traps,
the dominant dynamical feature is the fundamental $m\!=\!1$
diocotron mode, which manifests as center-of-mass (c.o.m.)
motion of the plasma cloud in the poloidal plane
\cite{Lachhvani2017-mh}. This behavior contrasts sharply
with that in linear traps, where electron plasmas may exist
in a variety of diocotron states
\cite{Fine1989-or,Bettega2008-vq,Kabantsev2014-ho}.
For example, axisymmetric equilibria such as the
(unperturbed) Rankine vortex are free of diocotron motion
\cite{Ganesh2002-ni,Sengupta2014-zg,Hurst2024-xb},
while other configurations may exhibit higher-order
($m\ge2$) diocotron modes with the c.o.m.\ remaining
stationary on the trap axis
\cite{Davidson1998-ao,Schecter2000-ji,Bettega2009-bn}.
In toroidal traps, however, the $m\!=\!1$ mode thus far
appears to be ubiquitous, with all observed dynamics
occurring in the presence of persistent c.o.m.\ orbital motion.

\rev{Access to an equilibrium free of this intrinsic motion
would provide a well-defined reference state for
systematically investigating other collective modes and
instabilities of toroidal non-neutral plasmas, as is
routinely possible in cylindrical traps
\cite{White1982-ud,Sengupta2017-up}.
In particular, such an equilibrium would facilitate
the characterization of individual modes in their
linear regime, allowing their characteristic frequencies
and growth rates to be determined before nonlinear
mode coupling becomes significant.}

Indeed, since the earliest experiments on toroidal 
confinement of non-neutral plasmas, electron clouds have 
consistently been observed to orbit in the poloidal plane
\cite{Clark1976-tr,Zaveri1992-dr,Khirwadkar1993-uu}. 
This motion produces a characteristic double-peaked 
wall-probe signal and is understood as the fundamental 
toroidal $m\!=\!1$ diocotron mode
\cite{Stoneking2004-sz,Pahari2006-tr,Lachhvani2017-mh}. 
Its appearance across different aspect ratios
\cite{Lachhvani2016-oa,Marler2008-yu} and initial plasma 
profiles\cite{Khamaru2019-ki,Sengupta2021-fv} suggests 
that it is intrinsic to toroidal electron plasma dynamics 
rather than a consequence of specific operating conditions. 
Recent SMARTEX-C experiments have greatly improved 
confinement by reducing neutral-pressure-driven ionization 
and suppressing ion-driven destabilization
\cite{Lachhvani2023-jq}; however, such advances mitigate 
extrinsic destabilizing mechanisms, while active control 
of the intrinsic toroidal $m\!=\!1$ orbit itself remains 
an open problem.

At a more fundamental level, the view that this 
geometry-associated $m\!=\!1$ motion is unavoidable 
was challenged by Khamaru et al.\cite{Khamaru2021-qs}, 
who demonstrated a previously unrecognized toroidal 
electron plasma equilibrium in which the $m\!=\!1$ 
diocotron mode is absent. In this quiescent state, 
obtained through entropy maximization\cite{Ganesh1996-yk} 
and supported by numerical simulations, the plasma adopts 
a specialized density distribution ($n(R,Z)$), a unique 
radially inward-shifted c.o.m.\ position on the axial 
midplane, and an elliptical envelope. Importantly, the 
c.o.m.\ remains stationary despite the toroidal geometry.

While this result establishes the theoretical possibility 
of a stationary-c.o.m.\ equilibrium, it also raises an 
experimental challenge: how can such a state be realized 
in practice? Directly loading the required equilibrium 
profile appears impractical in realistic devices. The 
present work addresses this access problem from a 
complementary direction: rather than reducing external 
destabilizing factors, we consider an ideal pure-electron 
plasma and introduce active nonlinear control for selecting 
the energy and amplitude of the intrinsic toroidal 
$m\!=\!1$ orbit.

A key insight motivating this approach is that the 
diocotron mode represents a negative-energy mode: the 
orbiting state possesses lower electrostatic energy than 
the corresponding quiescent equilibrium containing the 
same number of particles
\cite{Prasad1986-id,Lansky1997-fx,Ganesh2002-ni,Hilsabeck2003-mp}. 
Consequently, increasing the electrostatic energy of the 
plasma provides a route toward reducing the orbital 
amplitude and approaching the quiescent configuration. 
Because the diocotron mode oscillates at a well-defined 
frequency
\cite{Marler2008-yu,Stoneking2009-he,Lachhvani2017-mh,Khamaru2019-ki}, 
it can resonantly exchange energy with an externally 
applied perturbation tuned near this frequency.

\rev{Building on this observation, we show that near-resonant 
driving of the toroidal $m\!=\!1$ diocotron mode transforms 
the conventional steady orbit into a new class of modulated 
trajectories---oscillating spiral orbits (OSO)---through 
which different orbital energy states become accessible. 
By interrupting the drive at selected phases of the OSO, 
the plasma can be retained in distinct steady orbital 
states, termed hysteretically selected orbits (HSO). 
Systematic reduction of the spatial extent of these orbits 
provides a practical pathway toward a stationary-c.o.m.\ 
plasma. More broadly, this demonstrates how resonant 
driving can provide access to otherwise inaccessible 
steady states of a nonlinear collective mode
\cite{Lv2022-uk}.}

We investigate this control mechanism using 2D3V
axisymmetric $(R,Z)$ particle-in-cell (PIC) simulations
of a pure electron plasma confined in a small-aspect-ratio
toroidal magnetic trap based on the SMARTEX-C
device~\cite{Pahari2006-tr}. We employ the axisymmetric
branch of PECXPIC, a GPU-accelerated electrostatic PIC
solver~\cite{Sengupta2020-af,Sengupta2015-ki}, whose
axisymmetric formulation for toroidal
traps~\cite{Sengupta2025-ks} offers substantial
computational advantages over earlier full 3D3V
simulations~\cite{Khamaru2019-ki,Sengupta2021-fv,
Khamaru2021-qs}.

\rev{The paper is organized as follows. Section~II describes
the numerical configuration and demonstrates the principle
of hysteretic control of the toroidal
$m\!=\!1$ orbit. Section~III examines the spectral
characteristics of OSO and their dependence on the
amplitude and frequency of the applied perturbation.
Section~IV examines the characteristics of HSO, including
their progressive orbital compression, rotation frequencies,
plasma configurations, and response to retuned perturbations.
Section~V presents the conclusions and discussion.

\section{Principle Demonstration}}
\label{sec:principle}

We employ 2D3V axisymmetric $(R,Z)$ Particle-in-Cell
(PIC) simulations to model a pure electron plasma confined
in a small-aspect-ratio toroidal magnetic trap with
rectangular cross-section. The trap extends radially from
$R\!=\!R_{in}\!=\!0.05\,\mathrm{m}$ to
$R\!=\!R_{out}\!=\!0.22\,\mathrm{m}$ and has a vertical
height of $0.32\,\mathrm{m}$, corresponding to a toroidal
aspect ratio of $1.59$ and a poloidal aspect ratio of
$1.88$. The confining toroidal magnetic field follows
the standard scaling $B(R)\propto 1/R$, with a magnitude
of $0.03\,\mathrm{T}$ at the inner wall. The trap geometry
is based on the SMARTEX-C device, except that SMARTEX-C
operates as an incomplete toroid, whereas the numerical
configuration considered here assumes full toroidal
symmetry~\cite{Pahari2006-tr}. In partial-toroid systems
such as SMARTEX-C, fast electron motion parallel to the
magnetic field samples the toroidal direction on a
timescale much shorter than the slow poloidal
($E\times B$) dynamics. Away from localized end effects,
the interior cross-sectional dynamics can therefore be
approximated by an axisymmetric toroidal model.

The plasma is initialized as a uniform-density rectangular
toroid centered at $R=0.099\,\mathrm{m}$,
$Z=0.160\,\mathrm{m}$, with a
$4.4\,\mathrm{cm}\times4.4\,\mathrm{cm}$ cross-section
and a density of $1.205\times10^{14}\,\mathrm{m}^{-3}$.
The initial cloud is cold in the poloidal plane, with
electrons carrying a uniform toroidal kinetic energy of
$2.84\,\mathrm{eV}$, equally distributed between the
$\pm\phi$ directions. Simulations are performed on a
uniform $(R,Z)$ grid using the axisymmetric branch of
PECXPIC, a GPU-accelerated electrostatic PIC solver that
has been extensively benchmarked and widely used for
modeling low-temperature and non-neutral
plasmas~\cite{Sengupta2020-af,Sengupta2015-ki}.
For toroidal traps, the axisymmetric
formulation~\cite{Sengupta2025-ks} provides substantial
improvements over previous full 3D3V
simulations~\cite{Khamaru2019-ki,Sengupta2021-fv,
Khamaru2021-qs} in computational speed, spatial
resolution, and particle resolution. Solver details and
simulation parameters are provided in the Appendix,
along with numerical validation and comparisons with
characteristic probe signals from earlier simulations
and SMARTEX-C experiments.

\begin{figure}
\centering
\includegraphics[scale=0.75]{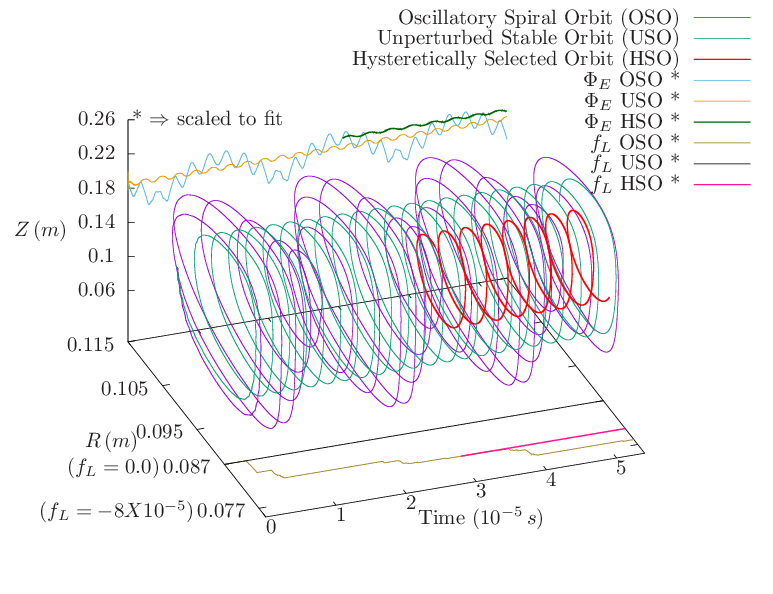}
\caption{Center-of-mass trajectories $(R_{mc},Z_{mc})$
of the unperturbed steady orbit (USO), oscillating
spiral orbit (OSO), and hysteretically selected orbit
(HSO), obtained by interrupting the perturbation at
$t\!=\!30.6\,\mathrm{\mu s}$. The OSO exhibits periodic
expansion and compression of the $m\!=\!1$ orbit,
while the HSO is retained in a reduced-amplitude,
higher-energy state following removal of the
perturbation. The electrostatic potential energies
$\Phi_E$ are plotted on the back wall
($R=0.115\,\mathrm{m}$), and the fractional changes
in particle number $f_L=N_e(t)/N_{e0}-1$ on the floor
plane ($Z=0$); both are independently scaled to fit
within the figure.}
\label{com}
\end{figure}

\begin{figure}
\centering
\includegraphics[scale=0.33]{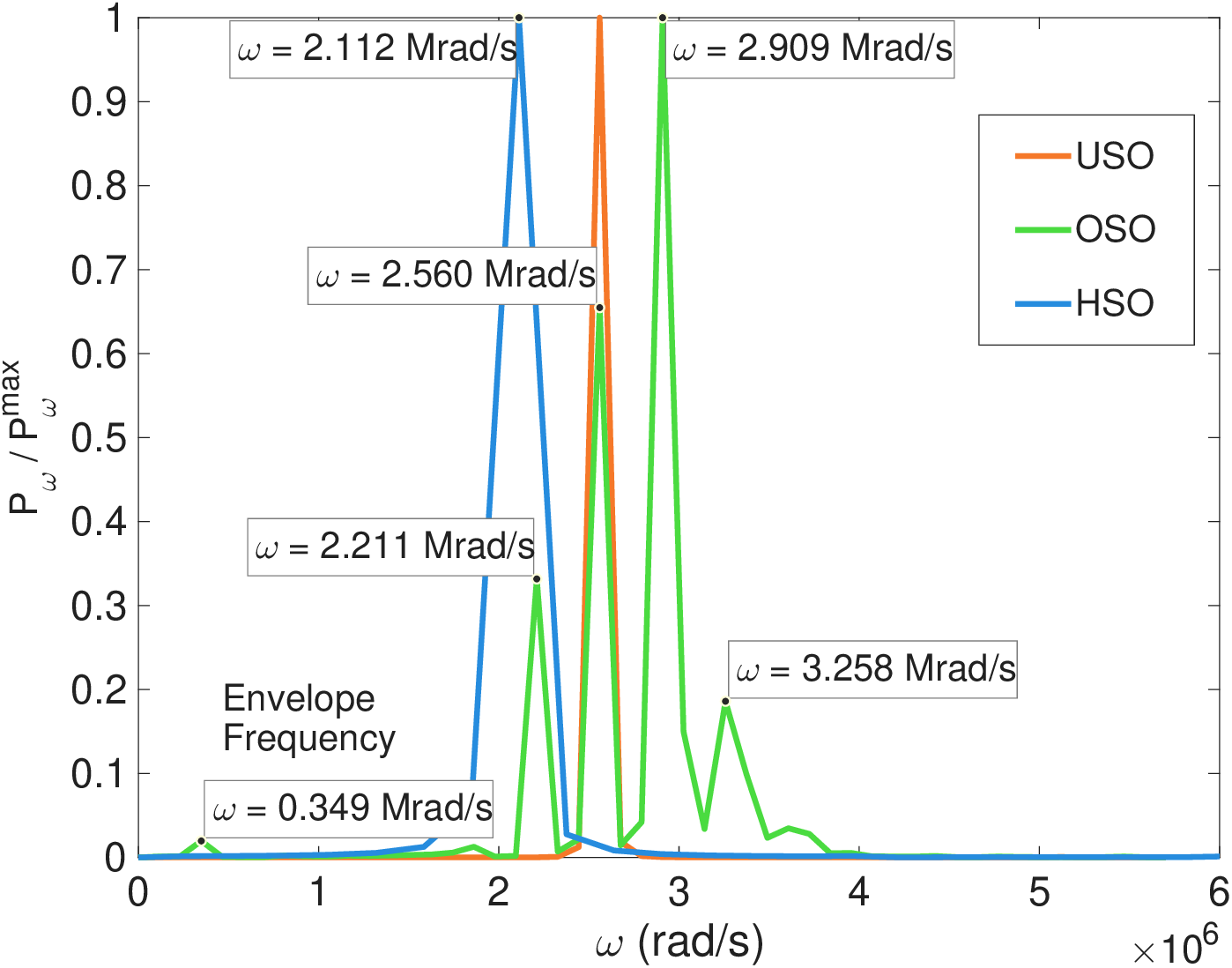}
\caption{Normalized FFT power spectra
$P_\omega/P_\omega^{\max}$ of $R_{mc}$ for the USO,
HSO, and OSO. The USO and HSO exhibit single dominant
peaks at $\omega_n=2.560\,\mathrm{Mrad/s}$ and
$\omega_{\rm HSO}\approx2.112\,\mathrm{Mrad/s}$,
respectively. The OSO exhibits nonlinear splitting
of the $m\!=\!1$ mode into discrete, nearly equally
spaced spectral components, whose characteristic
spacing corresponds to the OSO envelope frequency
$\omega_{env}$, also visible as a low-frequency peak.}
\label{spec}
\end{figure}

As the objective of this work is to control the
center-of-mass (c.o.m.) motion of the electron cloud,
it is convenient to track its trajectory in the poloidal
$(R,Z)$ plane. The trajectory of the freely evolving
cloud, referred to as the unperturbed steady orbit
(USO), is shown in Fig.~\ref{com}. During a short-lived
($\sim\mathrm{\mu s}$) transient, the initially loaded
uniform-density profile reorganizes through nonlinear
Kelvin--Helmholtz instabilities into an elliptically
shaped equilibrium with density contours centered about
the c.o.m.~\cite{Khamaru2019-ki,Sengupta2021-fv},
after which the structure executes a steady $m\!=\!1$
diocotron orbit (see Appendix for representative
evolution). The resulting motion has a well-defined
trajectory and natural frequency
$\omega_n=2.560\,\mathrm{Mrad/s}$ (Fig.~\ref{spec}).
Both particle number and energy remain conserved during
the steady evolution.

Although the trajectory in Fig.~\ref{com} appears nearly
circular due to the chosen plotting scale, the actual
orbit is strongly anisotropic. The motion is predominantly
axial, spanning $Z\approx0.075\,\mathrm{m}$ to
$Z\approx0.225\,\mathrm{m}$ about the midplane at
$Z=0.16\,\mathrm{m}$, while the radial excursion is
comparatively limited, between $R\approx0.08\,\mathrm{m}$
and $R\approx0.11\,\mathrm{m}$, with the trap mid-radius
located further outward at $R=0.135\,\mathrm{m}$.
Consequently, the orbit consists of extended axial motion
with gradual radial excursions and sharp axial turning
points, remaining confined close to the inner wall.
This geometric feature is common to all trajectories
shown in Fig.~\ref{com}.

To manipulate this motion, we introduce a localized
oscillating perturbation at the outer radial wall
($R=R_{out}$) near the poloidal midplane. The perturbation
amplitude is chosen to be comparable to the electrostatic
potential variation across the orbit ($\sim\mathrm{kV}$),
while its frequency $\omega_a$ is selected close to the
natural diocotron frequency $\omega_n$, enabling
near-resonant energy exchange with the $m\!=\!1$ mode.
The numerical implementation of the applied potential,
designed to preserve boundary continuity and avoid
spurious numerical artifacts, is described in the
Appendix.

The perturbation location is critical. Inner-wall
perturbations strongly interact with the inward-displaced
plasma, causing heating and particle loss, while top or
bottom perturbations introduce asymmetries due to the
predominantly axial motion. The outer wall instead
provides sufficient separation for controlled,
symmetric midplane perturbation.

For the present demonstration, we consider a perturbation
of the form $V_{ptb}=V_{ps}\sin(\omega_a t)$, with
$V_{ps}=1600\,\mathrm{V}$ and
$\omega_a=2.575\,\mathrm{Mrad/s}$, chosen slightly above
$\omega_n$. As discussed in the following section,
precise tuning to $\omega_n$ is not necessary to obtain
the orbital modulation required for hysteretic control.
The initial phase relation between $V_{ptb}$ and the
cloud orbit is also found to be immaterial, with different
initial phases producing similar subsequent orbital
modulation.

The poloidal trajectory of the same initial cloud evolved
under the applied perturbation is shown as the magenta
curve in Fig.~\ref{com}. In contrast to the USO, the
perturbed trajectory exhibits a distinct inward--outward
oscillatory spiral structure in the poloidal plane.
We refer to such trajectories as oscillating spiral
orbits (OSO), which represent a modulation of the
underlying $m\!=\!1$ motion, with the orbital amplitude
undergoing periodic expansion and compression.

As the $m\!=\!1$ diocotron mode is a negative-energy mode,
changes in orbital amplitude are reflected in the
electrostatic potential energy $\Phi_E$ of the cloud.
The OSO potential energy oscillates about the steady
USO level, exceeding it during compressed orbits and
falling below it during expanded orbits, as seen in
Fig.~\ref{com}.

\begin{figure}
\centering
\includegraphics[scale=0.6]{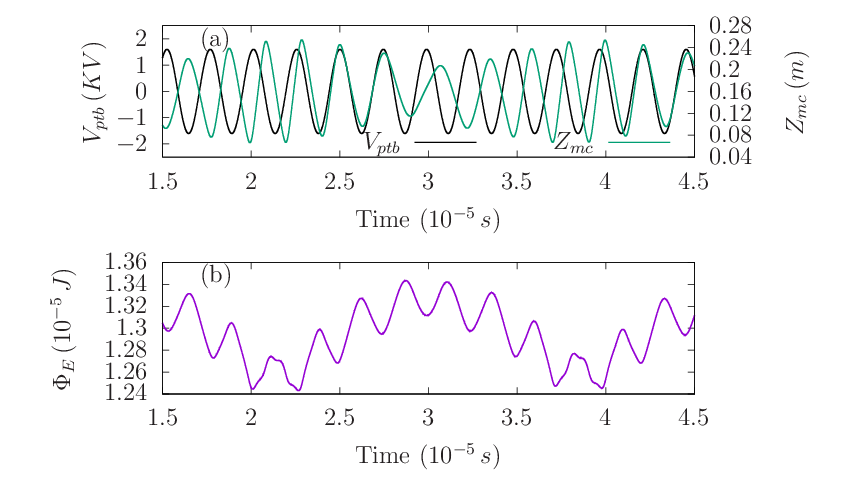}
\caption{(a) Representative OSO segment showing the
axial center-of-mass coordinate $Z_{mc}$ and the
applied perturbation voltage $V_{ptb}$.
(b) Corresponding electrostatic potential energy
$\Phi_E$ of the electron cloud. The evolving phase
relation between the orbital motion and the applied
perturbation is accompanied by modulation of the
orbital energy and amplitude.}
\label{eng}
\end{figure}

To elucidate the mechanism underlying the OSO, we examine
the energetics of the cloud in relation to the applied
perturbation. Figure~\ref{eng}(a) shows the perturbing
voltage $V_{ptb}$ together with the axial c.o.m.\
coordinate $Z_{mc}$, while Fig.~\ref{eng}(b) shows the
corresponding evolution of $\Phi_E$. Under the
near-resonant perturbation, nonlinear phase--energy
coupling produces a slow evolution of the relative
phase, resulting in alternating intervals of phase
alignment and separation.

As $Z_{mc}$ and $V_{ptb}$ drift toward phase alignment
(their peaks approaching overlap), $\Phi_E$ decreases,
accompanied by an increase in the amplitude of $Z_{mc}$,
which serves as a measure of the orbital amplitude.
Conversely, as the two signals drift away from alignment,
$\Phi_E$ increases, leading to a reduction in orbital
amplitude. The modulation of the orbital amplitude is
thus associated with the phase-dependent exchange of
energy between the applied perturbation and the plasma,
as reflected in Fig.~\ref{eng}.

Importantly, the resulting OSO envelope cannot be
attributed to the fundamental linear beat between
$\omega_a$ and $\omega_n$, which would occur at
$|\omega_a-\omega_n|=0.015\,\mathrm{Mrad/s}$ and is
significantly smaller than the observed modulation
frequency. Instead, the envelope arises from a nonlinear
interaction between the driven $m\!=\!1$ mode and the
applied perturbation. This is evidenced in
Fig.~\ref{spec}, which shows the frequency spectra of
$R_{mc}$. In contrast to the single dominant peak of
the USO at $\omega_n$, the OSO spectrum exhibits a set
of discrete, nearly equally spaced spectral components.
Their characteristic spacing, $\Delta\omega$, closely
matches the observed envelope frequency $\omega_{env}$,
indicating that the envelope modulation arises from
the nonlinear splitting of the $m\!=\!1$ mode rather
than a simple linear beat. The dependence of this
splitting on the applied perturbation is examined in
Sec.~III.

The resulting envelope provides access to a range of
orbital amplitudes and corresponding energy levels,
extending both above and below the USO energy.
By interrupting the perturbation at an appropriate phase
of the OSO envelope, the plasma can be retained in a
steady orbit at a selected energy level. This forms
the basis for hysteretic state selection.

In particular, by switching off the perturbation during
the compression phase of the OSO envelope, the electron
cloud is retained in a higher-energy $m\!=\!1$ state
with a reduced orbital amplitude. We refer to such a
state as a hysteretically selected orbit (HSO).
In Fig.~\ref{com}, the HSO is markedly compressed
relative to the USO, while its steady potential energy
lies above the USO level and close to the peak values
attained during the OSO, consistent with the
negative-energy nature of the $m\!=\!1$ mode.
The corresponding spectrum in Fig.~\ref{spec} shows
that the HSO settles into a single dominant frequency,
$\omega_{\rm HSO}\approx2.112\,\mathrm{Mrad/s}$,
shifted below the natural USO frequency $\omega_n$.
Both the USO and HSO conserve particle number $N_e$
(see Fig.~\ref{com}). In contrast, the OSO exhibits a
small but finite particle loss, with the fractional
change $f_L=N_e(t)/N_{e0}-1$ reaching approximately
$-8\times10^{-5}$ over $50\,\mu\mathrm{s}$.
Taken together, these observations establish that the
hysteretic transition provides access to a distinct
undriven $m\!=\!1$ orbital state with reduced amplitude.

\begin{figure}
\centering
\includegraphics[scale=0.7]{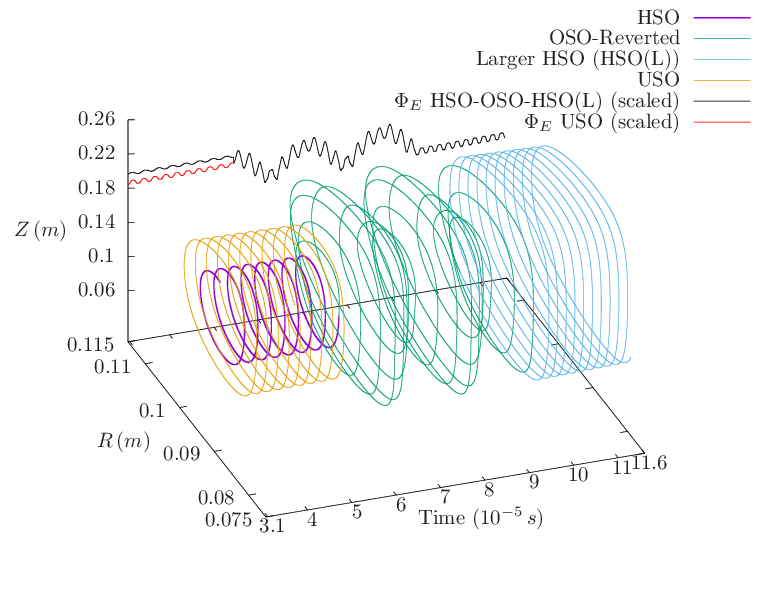}
\caption{Drive-mediated hysteretic control of the
$m\!=\!1$ orbit. The HSO trajectory is driven back
into the OSO by reapplying the original perturbation
$V_{ptb}$ and subsequently retained in a
larger-amplitude, lower-energy hysteretic state,
HSO(L), by interrupting the perturbation during the
expansion phase. The USO trajectory is shown for
reference. Corresponding scaled electrostatic
potential energies $\Phi_E$ are plotted on the
back wall ($R=0.115\,\mathrm{m}$); the
HSO--OSO--HSO(L) curve represents a single continuous
evolution, while the USO energy is shown separately.}
\label{revt}
\end{figure}

The HSO does not yet correspond to a quiescent state
with vanishing center-of-mass motion; however, it is
not a terminal state. Reapplying the original
near-resonant perturbation drives the HSO back into
the OSO, restoring access to the range of orbital
states of the original driven manifold. By interrupting
the perturbation during a different phase of the OSO
envelope, the plasma can then be retained in a different
hysteretically selected state. In Fig.~\ref{revt}, this
is demonstrated by driving the HSO back into the OSO
and subsequently selecting a larger-amplitude,
lower-energy state, denoted HSO(L), whose potential
energy lies below both the HSO and USO levels.

\begin{figure*}[!p]
\centering

\begin{minipage}[t]{0.46\textwidth}
    \centering
   (a)\includegraphics[width=\linewidth]{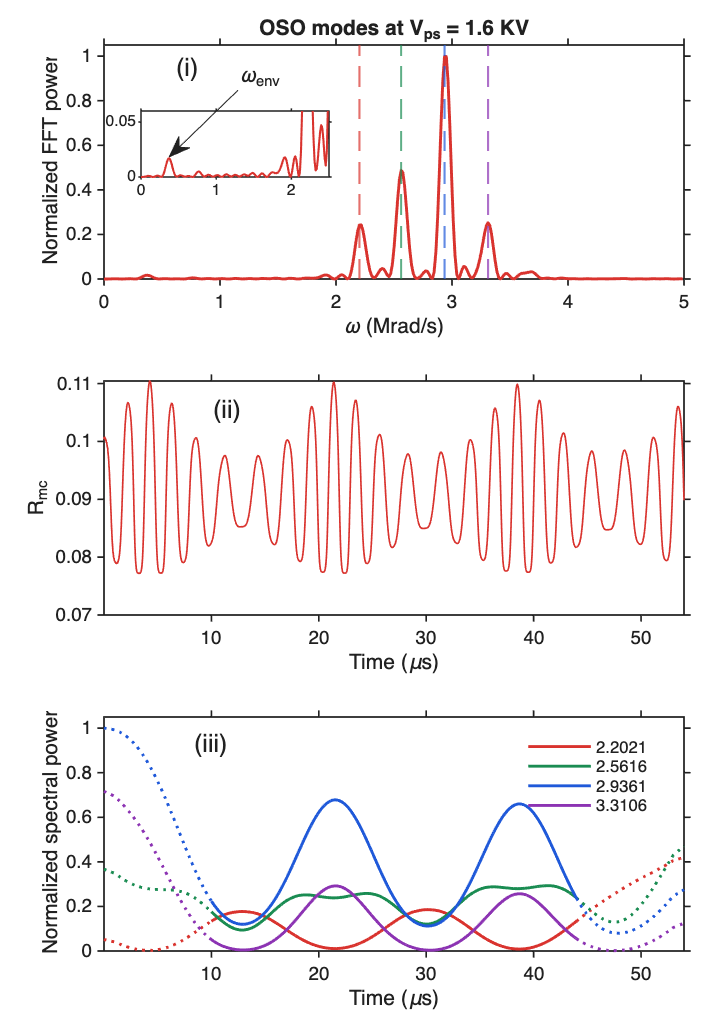}
\end{minipage}
\hfill
\begin{minipage}[t]{0.46\textwidth}
    \centering
   (b)\includegraphics[width=\linewidth]{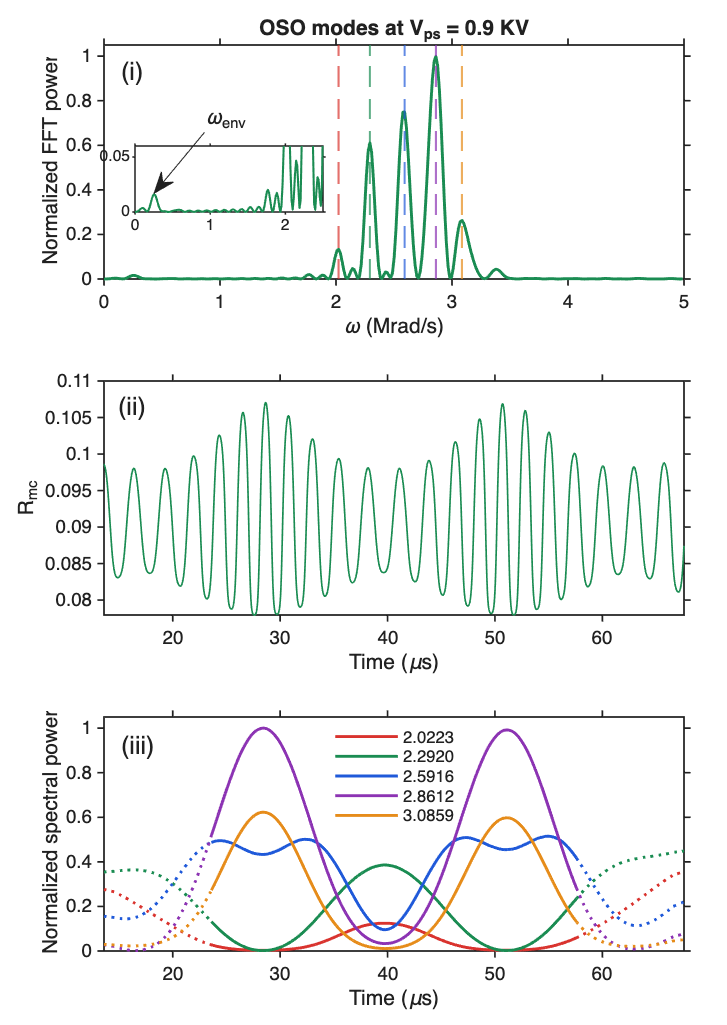}
\end{minipage}

\vspace{0.4cm}

\begin{minipage}[t]{0.46\textwidth}
    \centering
    \vspace{0pt}
 (c)\includegraphics[width=\linewidth]{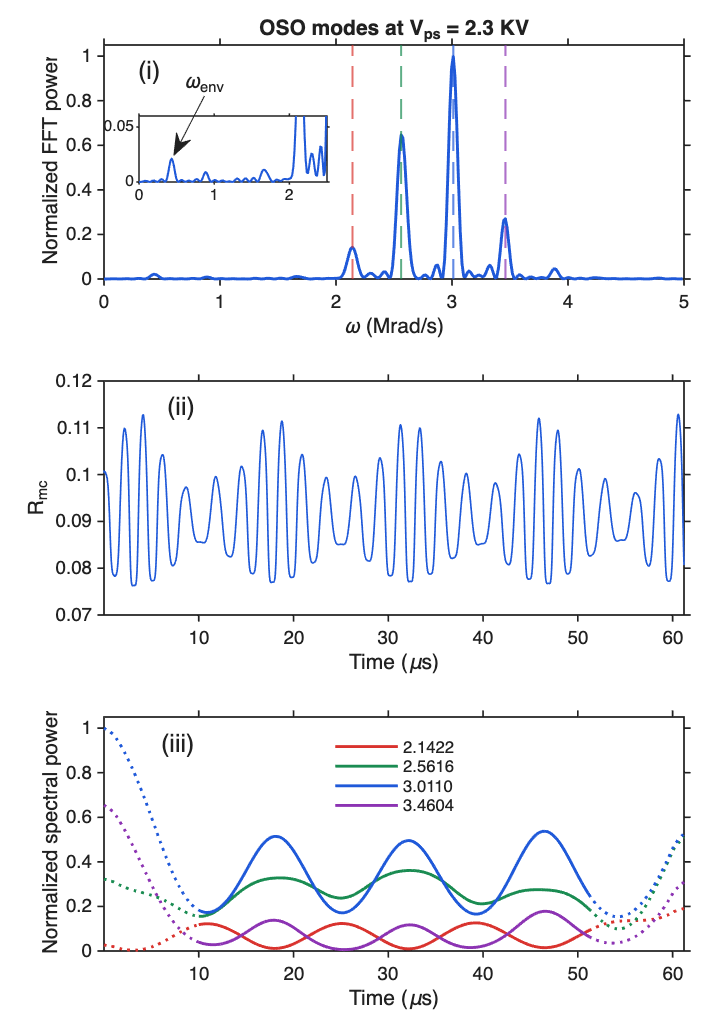}
\end{minipage}
\hfill
\begin{minipage}[t]{0.46\textwidth}
    \centering
    \vspace{0pt}

  (d)\includegraphics[width=\linewidth]{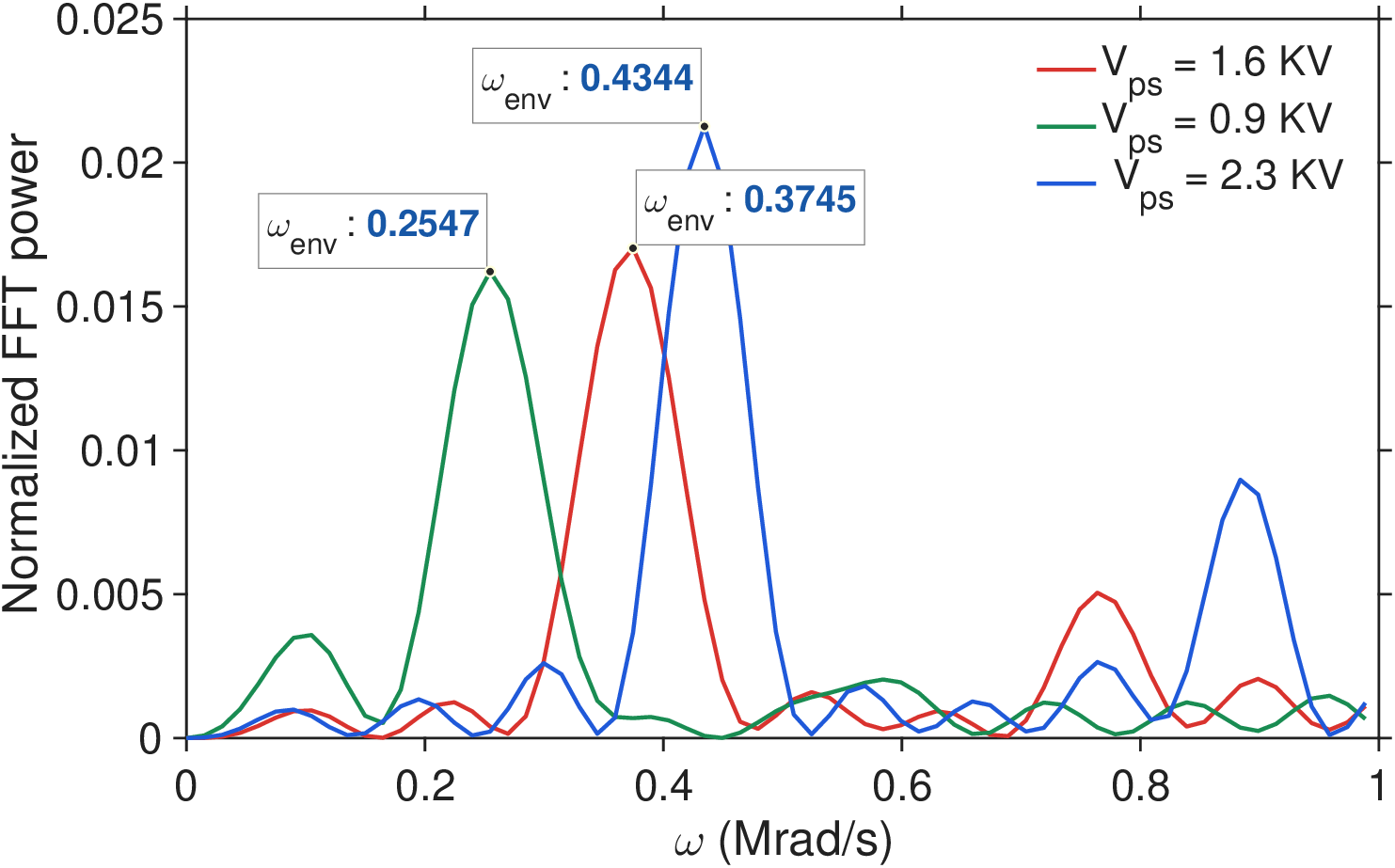}

    \vspace{0.3cm}

  (e)\includegraphics[width=\linewidth]{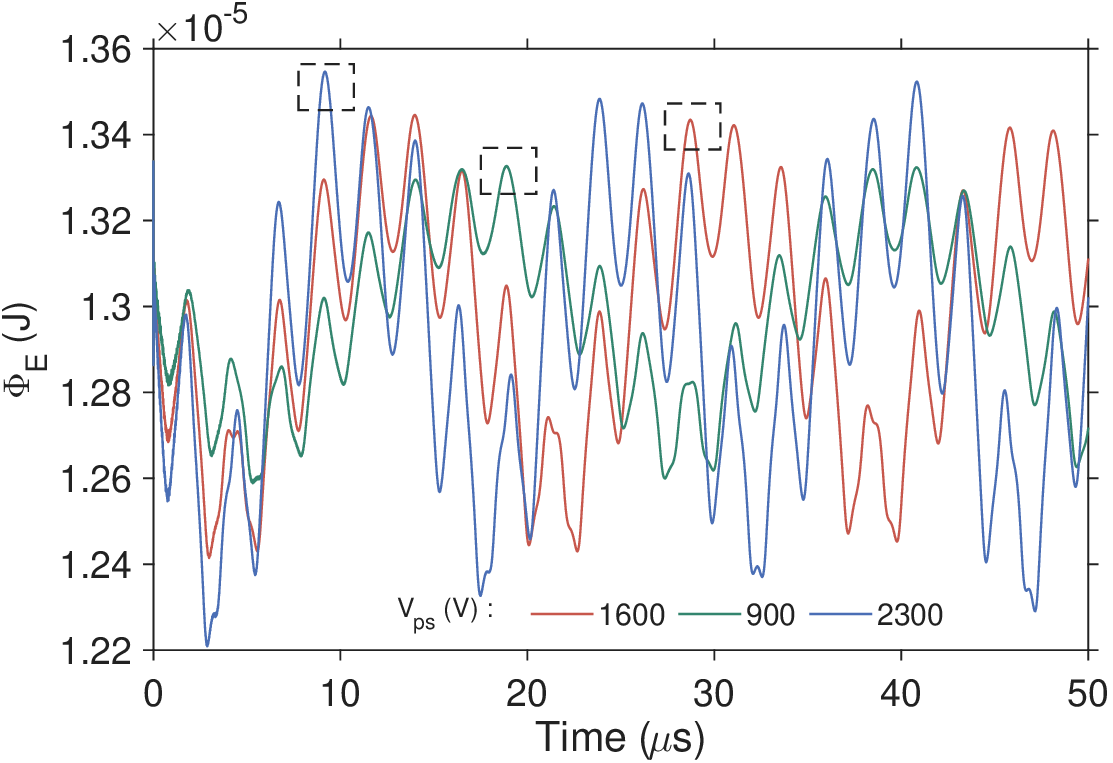}

\end{minipage}

\caption{
Spectral and energetic characteristics of the OSO for
(a) $V_{ps}=1.6$, (b) $0.9$, and (c) $2.3$~kV, showing
(i) normalized Fourier spectra of $R_{mc}$,
(ii) temporal evolution of $R_{mc}$, and
(iii) time-resolved spectral powers of selected components.
(d) Comparison of the low-frequency spectra associated
with envelope modulation.
(e) Evolution of the electrostatic potential energy,
$\Phi_E$, for the three OSOs. Boxed regions indicate
the desired envelope phases for hysteretic selection.
}

\label{osochar}
\end{figure*}

 This drive-mediated re-access demonstrates controlled
navigation between different orbital energy states of
the $m\!=\!1$ mode through coupling to and decoupling
from the driven OSO dynamics.
Multiple steady orbital states can thus be accessed
within a single plasma shot. \rev{The extent of orbital
modulation accessible through the OSO, the identification
of suitable phases for hysteretic state selection, and
the characteristics of the resulting HSO are examined
in the following sections.}

\begin{revision}

\section{OSO Characteristics}

Having demonstrated the hysteretic accessibility of different
orbital energy states through the OSO, we now examine the
underlying characteristics of the driven motion and their
dependence on the amplitude of the applied perturbation.
Figures~\ref{osochar}(a)--(c) compare the spectral and temporal
characteristics of the OSOs generated with
$V_{ps}=1.6$, $0.9$, and $2.3$~kV, respectively, at the same
near-resonant applied frequency, $\omega_a$.
In contrast to the single dominant frequency characterizing
the USO, the OSO exhibits a splitting of the original $m=1$
spectral peak into four to five nearly equidistant components,
with the frequency separation increasing with perturbation
amplitude.

The Fourier spectra (top panels of
Figs.~\ref{osochar}(a)--(c)) are obtained from the
mean-subtracted time series of $R_{mc}$ without additional
windowing. Zero-padding is employed to provide finer
spectral sampling, and the spectral power is normalized
to its maximum independently for each simulation.

The spectral splitting introduces a slower characteristic
timescale into the orbital motion, manifested as the periodic
envelope modulation of $R_{mc}$. As shown in
Fig.~\ref{osochar}(d), the envelope frequency,
$\omega_{\rm env}$, increases systematically with
perturbation amplitude. Table~\ref{tab:osochar} summarizes
the envelope frequencies, individual split spectral
frequencies, $\omega_j$, and their mean separation,
$\Delta\omega$, for the three OSOs.
The close agreement between $\omega_{\rm env}$ and
$\Delta\omega$ indicates that the envelope modulation
arises from the interference of the split spectral
components. The dependence of both the spectral splitting
and the envelope frequency on the perturbation amplitude
indicates that the OSO is a driven nonlinear response of
the natural $m=1$ mode rather than an independent plasma
eigenmode.

\begin{table}[t]
\caption{Spectral characteristics of the OSOs generated at
different perturbation amplitudes, $V_{ps}$, for a fixed
applied frequency $\omega_a=2.575$~Mrad/s and an unperturbed
orbital frequency $\omega_n=2.560$~Mrad/s.
Here, $\Delta\omega$ denotes the mean separation between
consecutive split spectral peaks. All angular frequencies
are expressed in Mrad/s.}
\label{tab:osochar}
\begin{ruledtabular}
\begin{tabular}{cccc}
$V_{ps}$ (kV) & $\omega_{\rm env}$ & $\omega_j$
& $\Delta\omega$ \\
\hline
              &        & 2.0223 &        \\
              &        & 2.2920 &        \\
0.9           & 0.2547 & 2.5916 & 0.2659 \\
              &        & 2.8612 &        \\
              &        & 3.0859 &        \\
\hline
              &        & 2.2021 &        \\
1.6           & 0.3745 & 2.5616 & 0.3695 \\
              &        & 2.9361 &        \\
              &        & 3.3106 &        \\
\hline
              &        & 2.1422 &        \\
2.3           & 0.4344 & 2.5616 & 0.4394 \\
              &        & 3.0110 &        \\
              &        & 3.4604 &        \\
\end{tabular}
\end{ruledtabular}
\end{table}

Further insight into the orbital dynamics is obtained by
examining the temporal evolution of the contributions of
individual spectral components. The lower panels of
Figs.~\ref{osochar}(a)--(c) show the time-resolved spectral
powers extracted through frequency-selective complex
demodulation using a Gaussian averaging window.
Within each case, the spectral powers are normalized by
a common maximum across all selected frequencies and times,
thereby preserving their relative contributions.
The dotted portions of the power traces indicate temporal
boundary regions with reduced frequency selectivity due
to truncation of the averaging window.
The relative contributions of the spectral components
vary systematically over the envelope cycle.
Higher-frequency components predominantly contribute
to the larger-amplitude, lower-energy orbital excursions,
whereas the contributions of lower-frequency components
become more prominent as the plasma approaches the
smaller-amplitude, higher-energy orbital states.

The corresponding evolution of the electrostatic potential
energy, $\Phi_E$, is compared in Fig.~\ref{osochar}(e).
Increasing the perturbation amplitude not only accelerates
the envelope modulation but also extends the range of
orbital energy states accessible through the OSO.
The near-resonant perturbation thus provides access to
progressively higher-energy, smaller-amplitude orbital
states as its amplitude is increased. 
The boxed regions identify the high-energy phases of the
respective OSO envelopes targeted for hysteretic selection
of the smallest accessible orbital states.

\begin{figure}
\centering
\includegraphics[scale=0.43]{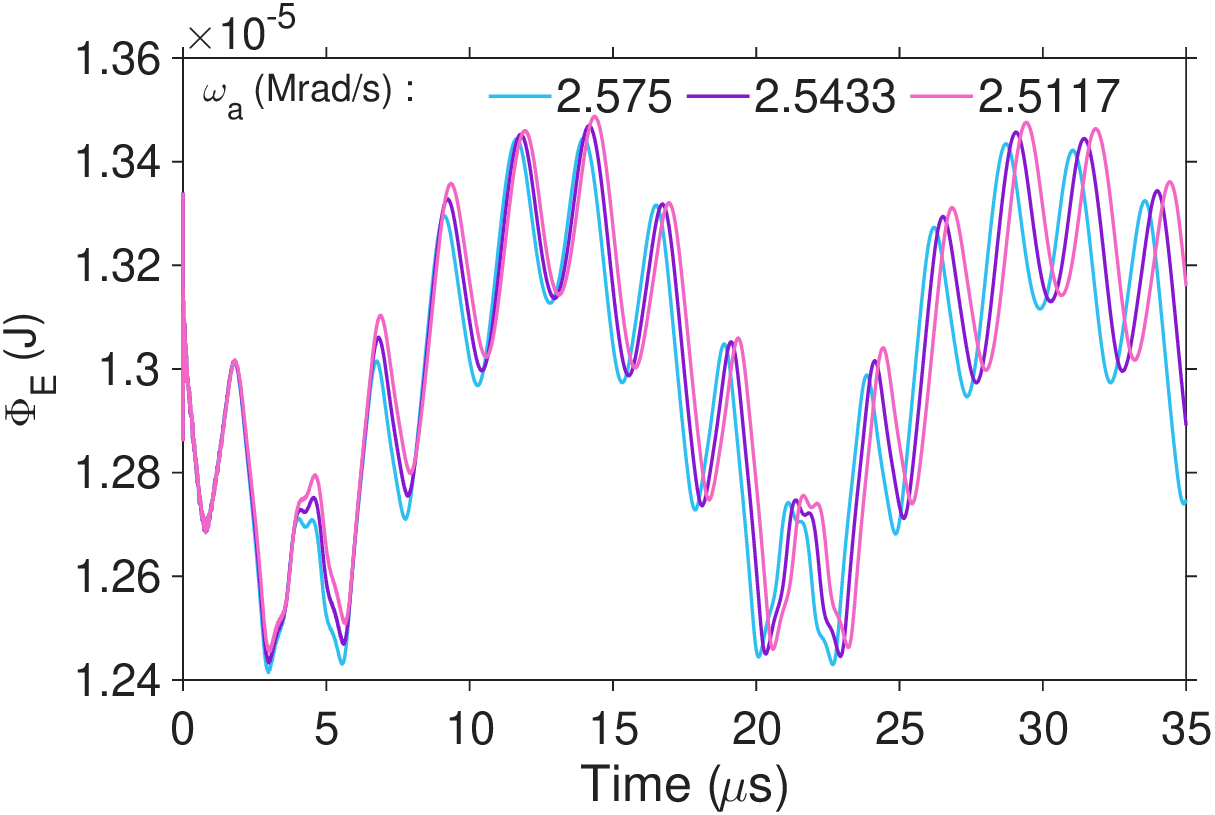}
\caption{Evolution of the electrostatic potential energy,
$\Phi_E$, for OSOs generated with $V_{ps}=1.6$~kV at
three near-resonant applied frequencies, $\omega_a$.}
\label{appfreq}
\end{figure}

In contrast, the OSO exhibits a relatively weak dependence
on the applied frequency within the near-resonant regime.
Figure~\ref{appfreq} compares the evolution of $\Phi_E$
for OSOs generated with $V_{ps}=1.6$~kV at three applied
frequencies, $\omega_a=2.575$, $2.5433$, and
$2.5117$~Mrad/s. Despite the differences in detuning
from $\omega_n$, the resulting OSOs exhibit nearly
identical energy excursions and comparable envelope
periodicities, with only small differences in their
temporal evolution. Within the parameter range explored,
the perturbation amplitude therefore provides a more
effective control parameter than the applied frequency
for extending the range of accessible orbital energy
states.

\begin{figure*}
\centering
\includegraphics[scale=0.5]{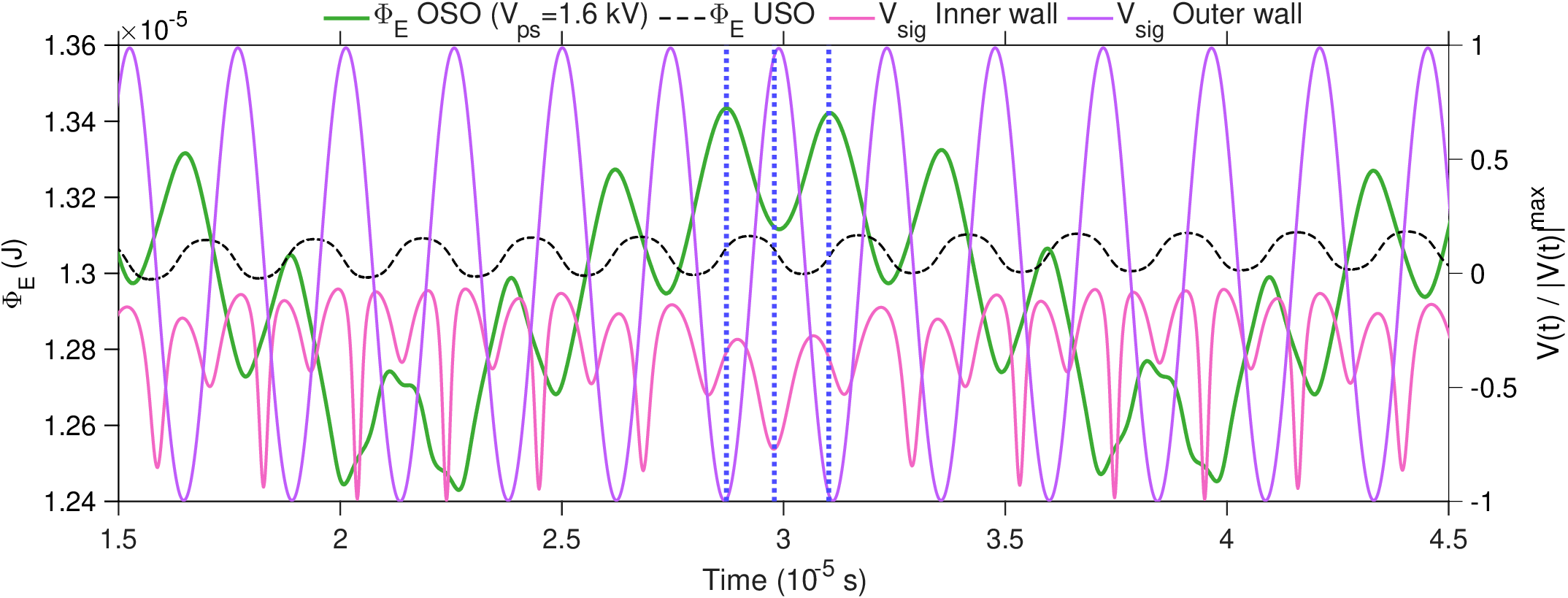}
\caption{Identification of the OSO switching phase using
the inner- and outer-wall probe signals for
$V_{ps}=1.6$~kV. Vertical dotted lines illustrate the
triangulation of the two signals to identify the desired
high-energy phase of the OSO. The USO energy is shown
for reference.}
\label{triangulate}
\end{figure*}

While the perturbation amplitude governs the range of
orbital states explored by the OSO, the phase at which
the perturbation is interrupted governs the orbital state
that can be hysteretically retained. Experimental
implementation of this scheme, however, requires
identification of the desired phase of the OSO through
non-destructive diagnostics. Capacitive wall probes,
commonly employed in non-neutral plasma experiments,
provide a means of monitoring the c.o.m.\ motion without
intercepting the plasma\cite{Singha2026-ev, Singha2025-xg}.

Figure~\ref{triangulate} illustrates this possibility for
the OSO generated with $V_{ps}=1.6$~kV by comparing
the evolution of $\Phi_E$ with the signals obtained from
probes located immediately inside the inner and outer walls
at the axial midplane.
The characteristic double-peaked structure of the inner-wall
probe signal provides information on the intra-orbital phase
of the c.o.m.\ motion. Identification of the inter-orbital
phase, associated with the slower envelope modulation,
however, requires distinguishing between successive
orbital excursions. This can be achieved by triangulating
the inner- and outer-wall probe signals, as illustrated
by the vertical dotted lines in Fig.~\ref{triangulate}.
Alternatively, the applied perturbation waveform at the
outer-wall midplane can be used in place of the outer-wall
probe signal, since the two oscillate in phase.

The combined information from these signals thus provides
an experimentally accessible means of identifying the
desired switching phase within the OSO.
Interrupting the perturbation at such phases for OSOs
generated with different perturbation amplitudes allows
systematic access to higher-energy HSOs with progressively
reduced c.o.m.\ motion, as demonstrated in the following
section.

\section{HSO Characteristics}

The HSO trajectories accessed from the three OSOs
discussed above are compared with the USO in
Fig.~\ref{hsofig}(a). The corresponding projections
onto the poloidal plane, with equal physical scaling
along the $R$ and $Z$ coordinates, are shown in
Fig.~\ref{hsofig}(b). Increasing the perturbation
amplitude enables access to progressively smaller
HSO trajectories. The orbital compression relative
to the USO along each coordinate is quantified as
\begin{equation}
    \mathcal{C}_{q} =
    \left(1-\frac{\Delta q_{\rm HSO}}
    {\Delta q_{\rm USO}}\right)\times100\%,
    \qquad q\in\{R,Z\},
    \label{eq:compression}
\end{equation}
where $\Delta R$ denotes the radial width of
the orbit at the $Z$-midplane and $\Delta Z$
denotes its peak-to-peak vertical extent.
As listed in Table~\ref{tab:hsochar}, the
compression increases along both coordinates,
with the radial compression consistently
exceeding the vertical compression.
For the HSO accessed from the $V_{ps}=2300$~V OSO,
the radial and vertical compressions reach
approximately $62\%$ and $52\%$, respectively.

\begin{figure}[t]
\centering

\begin{minipage}[c]{0.75\columnwidth}
    \centering
    \includegraphics[width=\linewidth]{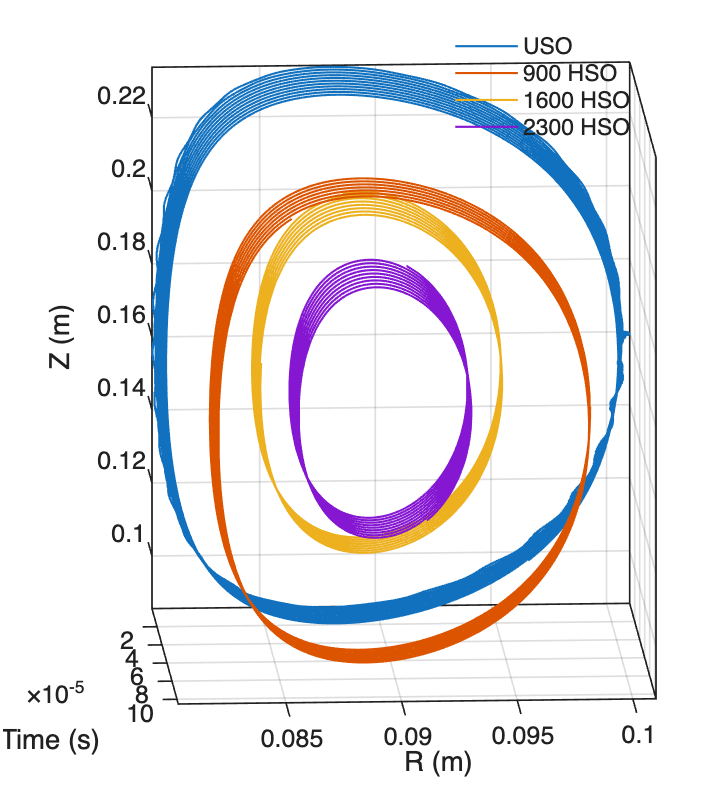}
    \par\smallskip
    (a)
\end{minipage}%
\hfill
\begin{minipage}[c]{0.25\columnwidth}
    \centering
    \includegraphics[width=\linewidth]{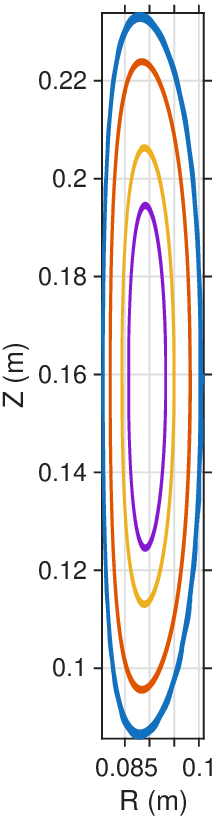}
    \par\smallskip
    (b)
\end{minipage}

\vspace{0.3cm}

\begin{minipage}{0.90\columnwidth}
    \centering
    \includegraphics[width=\linewidth]{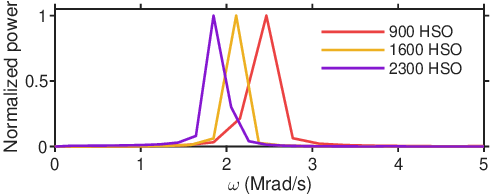}
    \par\smallskip
    (c)
\end{minipage}

\caption{HSO trajectories and Fourier spectra.
(a) Front-on three-dimensional view of the USO
and HSO trajectories.
(b) Corresponding projections onto the poloidal
plane with equal physical scaling along the $R$
and $Z$ coordinates, illustrating the progressive
orbital compression.
(c) Normalized Fourier power spectra of $R_{mc}$
for the three HSOs, showing the reduction in
characteristic orbital frequency with increasing
orbital compression.}
\label{hsofig}

\end{figure}

The corresponding Fourier power spectra of $R_{mc}$
[Fig.~\ref{hsofig}(c)] reveal that the progressive
orbital compression is accompanied by a slowing
down of the orbital rotation. The characteristic
HSO frequency decreases from $2.464$ to
$1.848$~Mrad/s across the three cases, compared
with the natural USO frequency of
$\omega_n=2.560$~Mrad/s. Notably, the characteristic
frequency of each HSO is distinct from the
identified split-mode frequencies of its parent OSO
(Table~\ref{tab:hsochar}). In particular, the
frequencies of the HSOs accessed from the
$V_{ps}=1600$ and $2300$~V OSOs lie below the
lowest identified spectral component of their
respective OSOs. These observations indicate
that the HSO does not represent a locked-in
spectral component of the OSO, but rather a
distinct orbital state accessed through the
OSO manifold. This distinction is consistent with the fact that
the OSO is a driven system, whereas the HSO evolves
in the absence of an external perturbation. There
is therefore no a priori reason for the HSO to
retain any of the OSO split-mode frequencies.
Rather, it represents a freely evolving orbital
mode with its own characteristic frequency at
the energy level hysteretically selected from
the OSO.

\begin{table}[t]
\centering
\caption{Split-mode frequencies ($\omega_{\rm OSO}$)
of the OSOs and the characteristic frequencies
($\omega_{\rm HSO}$) of the corresponding HSOs,
together with their radial ($\mathcal{C}_R$) and
vertical ($\mathcal{C}_Z$) orbital compressions
relative to the USO. The natural USO frequency is
$\omega_n=2.560$~Mrad/s.}
\label{tab:hsochar}
\begin{ruledtabular}
\begin{tabular}{ccccc}
$V_{ps}$ & $\omega_{\rm OSO}$ & $\omega_{\rm HSO}$
& $\mathcal{C}_R$ & $\mathcal{C}_Z$ \\
(V) & (Mrad/s) & (Mrad/s) & (\%) & (\%) \\
\hline
     & 2.022 &       &      &      \\
     & 2.292 &       &      &      \\
900  & 2.592 & 2.464 & 18.3 & 12.7 \\
     & 2.861 &       &      &      \\
     & 3.086 &       &      &      \\
\hline
     & 2.202 &       &      &      \\
1600 & 2.562 & 2.112 & 46.6 & 36.4 \\
     & 2.936 &       &      &      \\
     & 3.311 &       &      &      \\
\hline
     & 2.142 &       &      &      \\
2300 & 2.562 & 1.848 & 61.9 & 52.1 \\
     & 3.011 &       &      &      \\
     & 3.460 &       &      &      \\
\end{tabular}
\end{ruledtabular}
\end{table}

The progressive reduction in the amplitude of the
$m=1$ orbit is also accompanied by a systematic
variation in the plasma profile. Unlike the
stationary center-of-mass state obtained by
Khamaru \textit{et al.}\cite{Khamaru2021-qs}, the HSOs considered here
still exhibit finite-amplitude center-of-mass
motion. A meaningful comparison of their profiles
therefore requires sampling at equivalent phases
of their respective orbits. Figure~\ref{hsocontours}
compares the electrostatic potential profiles of
the three HSOs, sampled closest to the $Z$-midplane
along the inward (upward-moving) arm of their
respective orbits, where magnetic compression of
the cloud is expected to be strongest.
The electrostatic potential, rather than the
electron density, is used for this comparison
as it provides smoother contours for resolving
subtle variations in the plasma structure.

The corresponding equipotential contours are
superposed in the lower panel of
Fig.~\ref{hsocontours}, with an expanded radial
scale relative to the axial scale. This emphasizes the radial variations while reducing
the visual prominence of minor axial offsets
relative to the $Z$-midplane arising from finite
temporal sampling of the profiles.
A subtle but systematic radial spreading of the
equipotential contours is observed with increasing
orbital compression. The differences are most
pronounced in the region occupied by the plasma,
with the contours progressively converging farther
away from the plasma, consistent with the common
electrostatic boundary conditions. The reduction
in the amplitude of the $m=1$ orbit is thus
accompanied by a systematic modification of the
underlying plasma structure.

\begin{figure*}[!t]
\centering

\begin{minipage}[t]{0.55\textwidth}
    \centering
    \vspace{0pt}

    \includegraphics[width=\linewidth]{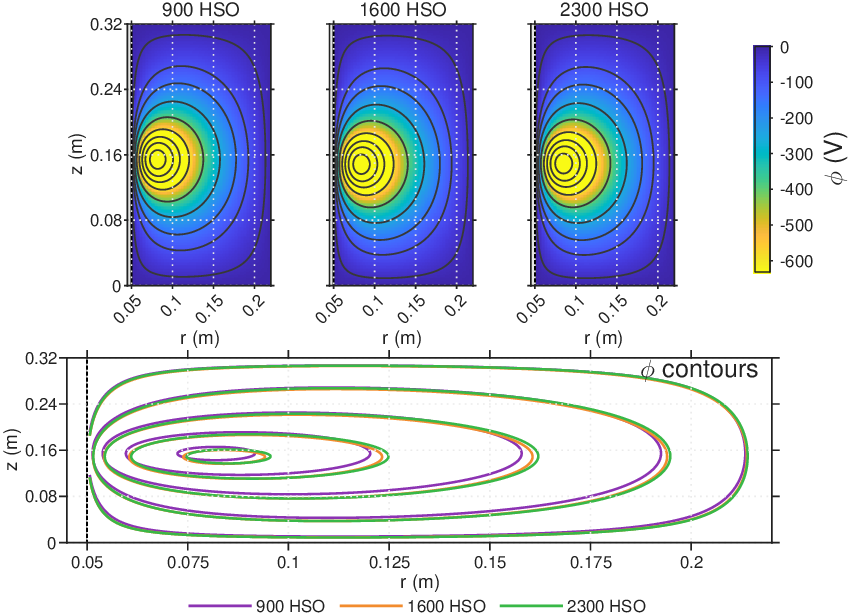}

    \caption{Electrostatic potential profiles of the
    HSOs accessed from the $V_{ps}=900$, $1600$, and
    $2300$~V OSOs, sampled closest to the $Z$-midplane
    along the inward arm of their respective orbits
    (upper panels).
    The corresponding equipotential contours are
    superposed in the lower panel, with an expanded
    radial scale relative to the axial scale to
    highlight the systematic radial variations
    accompanying orbital compression.}
    \label{hsocontours}
\end{minipage}
\hfill
\begin{minipage}[t]{0.42\textwidth}
    \centering
    \vspace{0pt}

    \includegraphics[width=\linewidth]{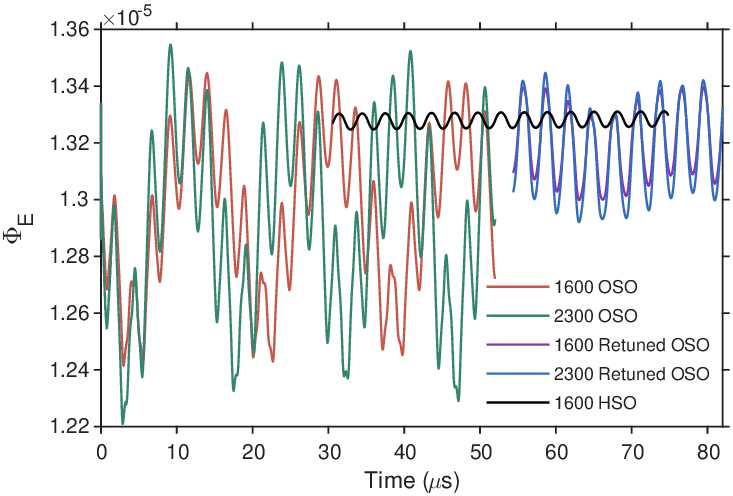}

    \caption{Evolution of the electrostatic potential
    energy, $\Phi_E$, for the original
    $V_{ps}=1600$ and $2300$~V OSOs
    ($\omega_a=2.575$~Mrad/s), compared with the
    driven states accessed from the $1600$~V HSO
    using the same perturbation amplitudes but with
    the applied frequency retuned to
    $\omega_a=\omega_{\rm HSO}=2.112$~Mrad/s.
    The energy evolution of the unperturbed
    $1600$~V-derived HSO (black curve) is shown
    for reference.}
    \label{retunedoso}
\end{minipage}

\end{figure*}

As demonstrated in Fig.~\ref{revt}, reapplication
of the original perturbation at
$\omega_a=2.575$~Mrad/s to the HSO restores access
to nearly the original OSO manifold. Given that
the HSO possesses its own characteristic orbital
frequency, it is natural to examine whether
retuning the perturbation to this frequency
allows access to still higher-energy orbital
states. Figure~\ref{retunedoso} compares the
evolution of $\Phi_E$ for the original
$V_{ps}=1600$ and $2300$~V OSOs with that obtained
by perturbing the $1600$~V HSO at the same two
amplitudes, but with the applied frequency
retuned to $\omega_a=\omega_{\rm HSO}
=2.112$~Mrad/s. The energy evolution of the
unperturbed $1600$~V-derived HSO is also shown for reference.

The retuned perturbations produce considerably
weaker energy modulations about the HSO energy
level, with little of the pronounced envelope
modulation characteristic of the original OSOs.
Furthermore, neither of the retuned cases provides
access to higher energy levels than those attained
in the corresponding original OSOs. These results
suggest that increasing the perturbation
amplitude at the original near-resonant
frequency is more effective in extending the
accessible range of orbital energy states than
successively retuning the perturbation to the
characteristic frequencies of the selected HSOs.

\section{Conclusions and Discussion}

\end{revision}

Using axisymmetric particle-in-cell simulations, we have
demonstrated a mechanism for hysteretic control of the
fundamental toroidal $m\!=\!1$ diocotron orbit.
The mechanism exploits the negative-energy nature of
the mode, whereby increasing the electrostatic energy
of the plasma reduces the amplitude of its c.o.m.\
motion. \rev{A near-resonant perturbation transforms the
USO into an OSO, characterized by nonlinear spectral
splitting of the original $m\!=\!1$ mode and a
corresponding envelope modulation of the orbital
amplitude. In effect, the applied perturbation
provides an ``energy ladder'' through which the
plasma can access orbital states both above and below
the USO energy level. The range of this ladder is
governed primarily by the perturbation amplitude
and is relatively insensitive to small frequency
detuning from resonance. Interrupting the perturbation
at an appropriate phase effectively removes the ladder,
retaining the plasma at a selected orbital energy level.}

\rev{Systematic selection of higher-energy states from
OSOs generated with increasing perturbation amplitudes
enables access to progressively smaller HSOs, with
radial and vertical orbital compressions of approximately
$62\%$ and $52\%$, respectively, achieved in the
present study. This compression is accompanied by
a slowing down of the orbital rotation and a systematic
modification of the underlying plasma structure.
The HSOs represent distinct, freely evolving orbital
states with their own characteristic frequencies,
rather than spectral components retained from the
driven OSO. Reapplying the original perturbation
restores access to the energy ladder, allowing the
plasma to navigate between higher- and lower-energy
orbital states. With the desired switching phases
identified through non-destructive wall-probe signals,
such control could be implemented experimentally
within a single plasma shot.}

\rev{An interesting distinction emerges between the
responses of the HSO to perturbations at the
original near-resonant frequency and at its own
characteristic orbital frequency. While the former
readily restores access to nearly the parent OSO
manifold [Fig.~\ref{revt}], the latter produces
considerably weaker energy excursions about the
HSO energy level [Fig.~\ref{retunedoso}], despite
a discernible envelope modulation. Within the
parameter range investigated, extending the energy
ladder by increasing the perturbation amplitude
at the original near-resonant frequency thus appears
more effective than successively retuning the
perturbation to the characteristic frequencies of
the selected HSOs. More fundamentally, this raises
the question of whether efficient resonant coupling
to the toroidal $m\!=\!1$ mode is preferentially
associated with its natural USO frequency, even
after the plasma has been retained in a different
orbital energy state with a distinct characteristic
frequency. The physical origin of this behavior
remains to be understood.}

\rev{While the earlier thermodynamic approach based on
entropy maximization established the existence of a
quiescent toroidal electron plasma
\cite{Khamaru2021-qs}, the present work approaches
the problem from a dynamical perspective, developing
an energetic pathway toward experimental access to
such a state. An open question, however, is whether
the present control mechanism remains effective as
the orbital amplitude approaches the linear regime.
It is conceivable that the maximum attainable
compression may leave a residual small-amplitude
$m\!=\!1$ orbit rather than a strictly stationary
c.o.m.\ equilibrium. Nevertheless, access to such
a state would itself constitute a significant
experimental advance. For example, starting from the
theoretically predicted quiescent equilibrium, numerical
investigations could examine the linear and subsequent
nonlinear evolution of higher-order diocotron modes
excited through controlled wall perturbations,
ion-resonance instabilities arising from a small
population of ions generated by electron-impact
ionization, or resistive-wall instabilities introduced
through appropriate modification of the electrostatic
boundary conditions. Starting from a sufficiently
compressed HSO, analogous investigations could be
performed experimentally in the presence of only weak
residual $m\!=\!1$ motion. This would bring the initial
states accessible experimentally and numerically into
closer correspondence than is possible with conventional
plasma loadings, facilitating more direct comparisons
of the resulting collective dynamics.}

The progressive orbital compression demonstrated here
thus provides a practical pathway toward a quiescent
toroidal electron plasma. The prospect of realizing
long-lived non-neutral plasmas with negligible or
vanishing c.o.m.\ motion in a toroidal geometry free
from end effects is also of broader interest to
antimatter confinement~\cite{Andresen2007-rd,
Gabrielse2007-oo,Danielson2015-bv}, precision
ion-trap and quantum-information
experiments~\cite{Heise2017-rq,Kaufmann2018-rl},
and toroidal vortex dynamics~\cite{Bradley2005-fo,
Liu2025-pf}. These results therefore motivate
experiments to realize and explore such states.

\begin{acknowledgments}
The simulations were performed using APE2PIC (Axisymmetric Parallelized Electrostatic 2D3V Particle-in-Cell), a code from the PECXPIC suite of electrostatic PIC solvers developed by the authors, M.S. and R.G. M.S. gratefully acknowledges A. Smolyakov for facilitating access to GPU-enabled high-performance computing resources through the Digital Research Alliance of Canada.
\end{acknowledgments}

\appendix
\section{Numerical Setup and Validation}

The simulations were performed using APE2PIC, the axisymmetric
electrostatic 2D3V particle-in-cell (PIC) code of the PECXPIC
suite. The PECXPIC architecture
\cite{Sengupta2021-fv,Sengupta2021-pa,Sengupta2025-ks},
hybrid CPU--GPU parallelization
\cite{Sengupta2025-ks,Tyushev2023-nd}, and benchmarking across
low-temperature
\cite{Sengupta2025-xs,Tyushev2023-nd,Sengupta2020-af}
and non-neutral plasma configurations
\cite{Sengupta2014-zg,Sengupta2015-ki,Khamaru2019-ki,Khamaru2021-qs}
have been documented previously. The axisymmetric formulation
follows that of the radial solver APE1PIC
\cite{Sengupta2025-ks,Sengupta2025-xs}, extending it to the
$(R,Z)$ plane. The simulation domain is discretized using a
$250\times250$ uniform grid with $\Delta R=0.68\,\mathrm{mm}$
and $\Delta Z=1.28\,\mathrm{mm}$. The plasma is represented by
$1.5\times10^6$ computational particles, advanced with a time
step of $\Delta t=5\,\mathrm{ps}$. The domain-averaged
particles-per-cell (ppc) count is 24. Since the confined electron
cloud occupies only a fraction of the simulation domain, the
effective ppc within the cloud is considerably higher
($\mathrm{ppc}_{\mathrm{eff}}\gtrsim168$, estimated conservatively
using four times the initial cloud area). For OSO generation,
the perturbing potential $V_{\mathrm{ptb}}(t)$ is imposed at the
axial midpoint of the outer radial wall and linearly tapered
to zero over five computational cells on either side as part
of the Dirichlet boundary condition, avoiding sharp localized
boundary fields.

\begin{figure*}
\centering
(a){\includegraphics[scale=0.255 ]{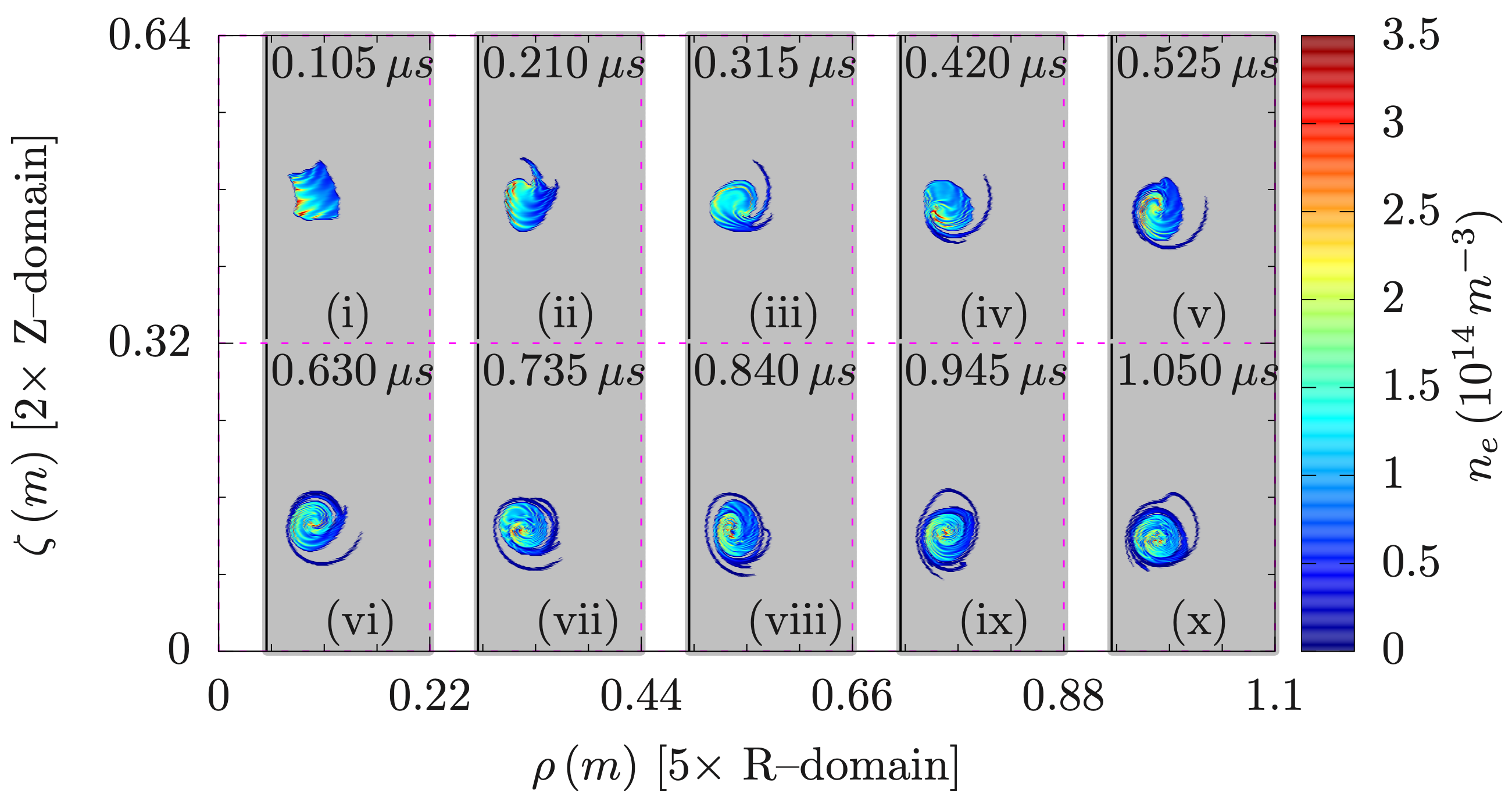}}
(b){\includegraphics[scale=0.196]{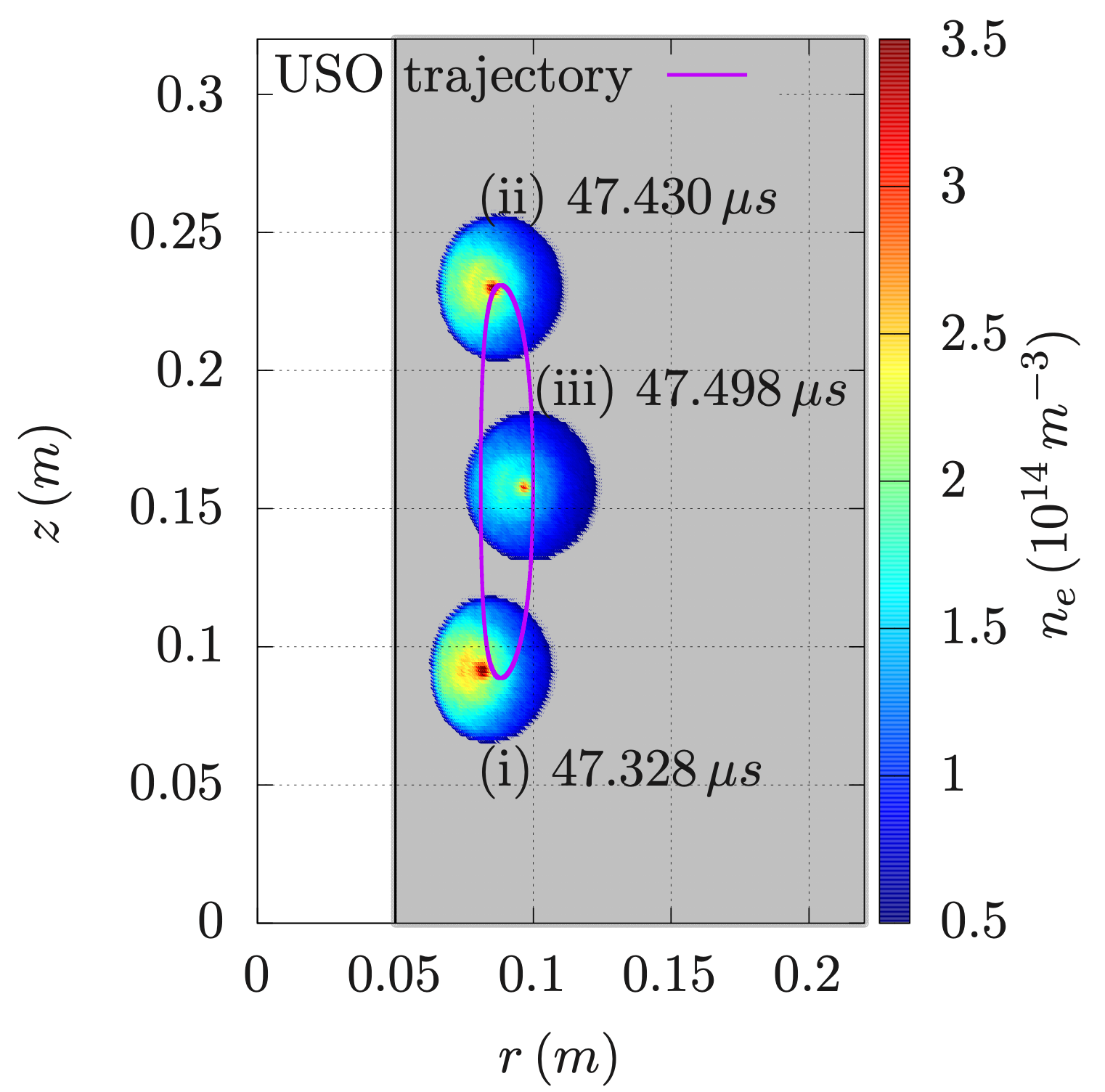}}
(c){\includegraphics[scale=0.162]{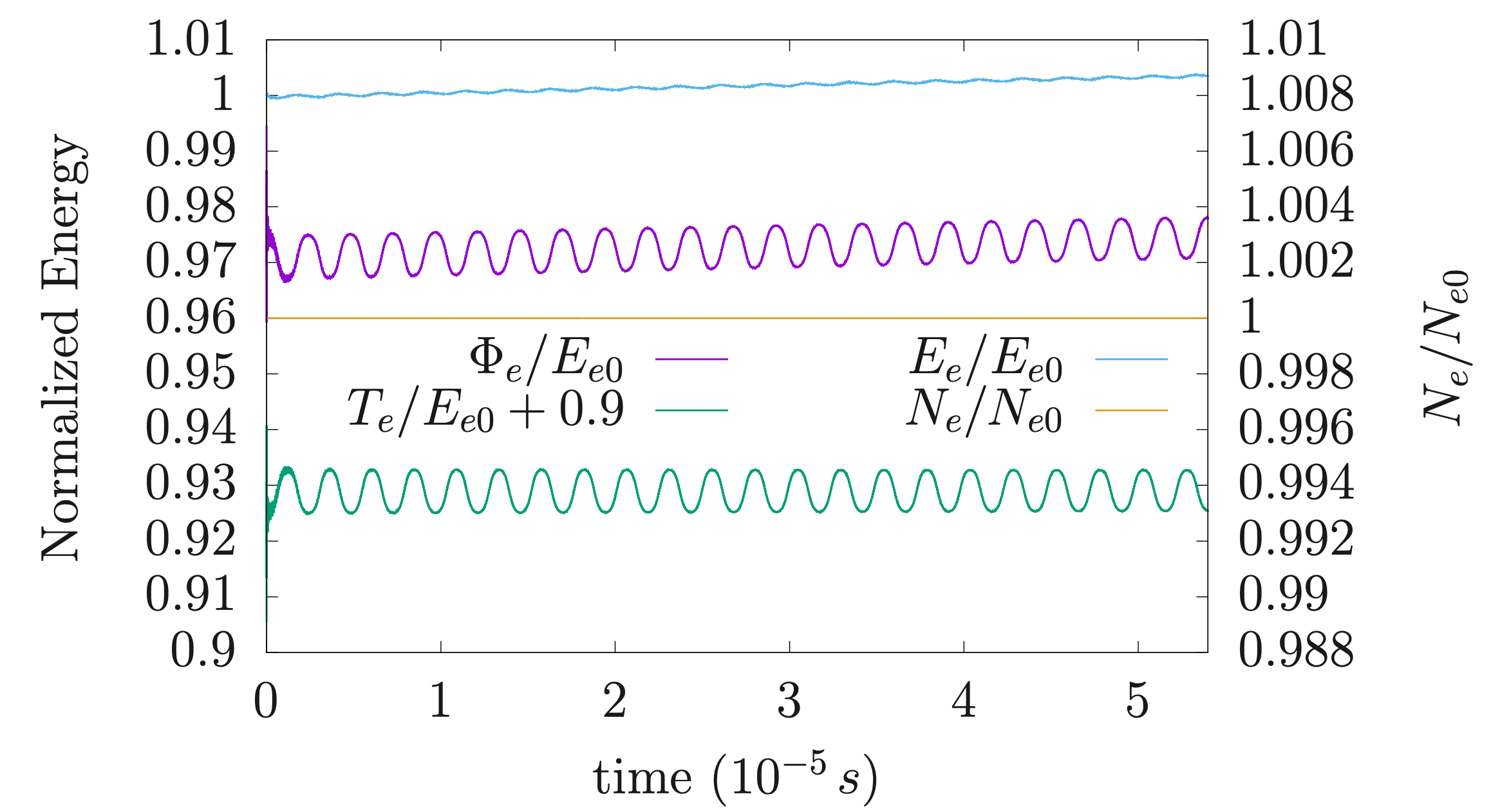}}
(d){\includegraphics[scale=0.192]{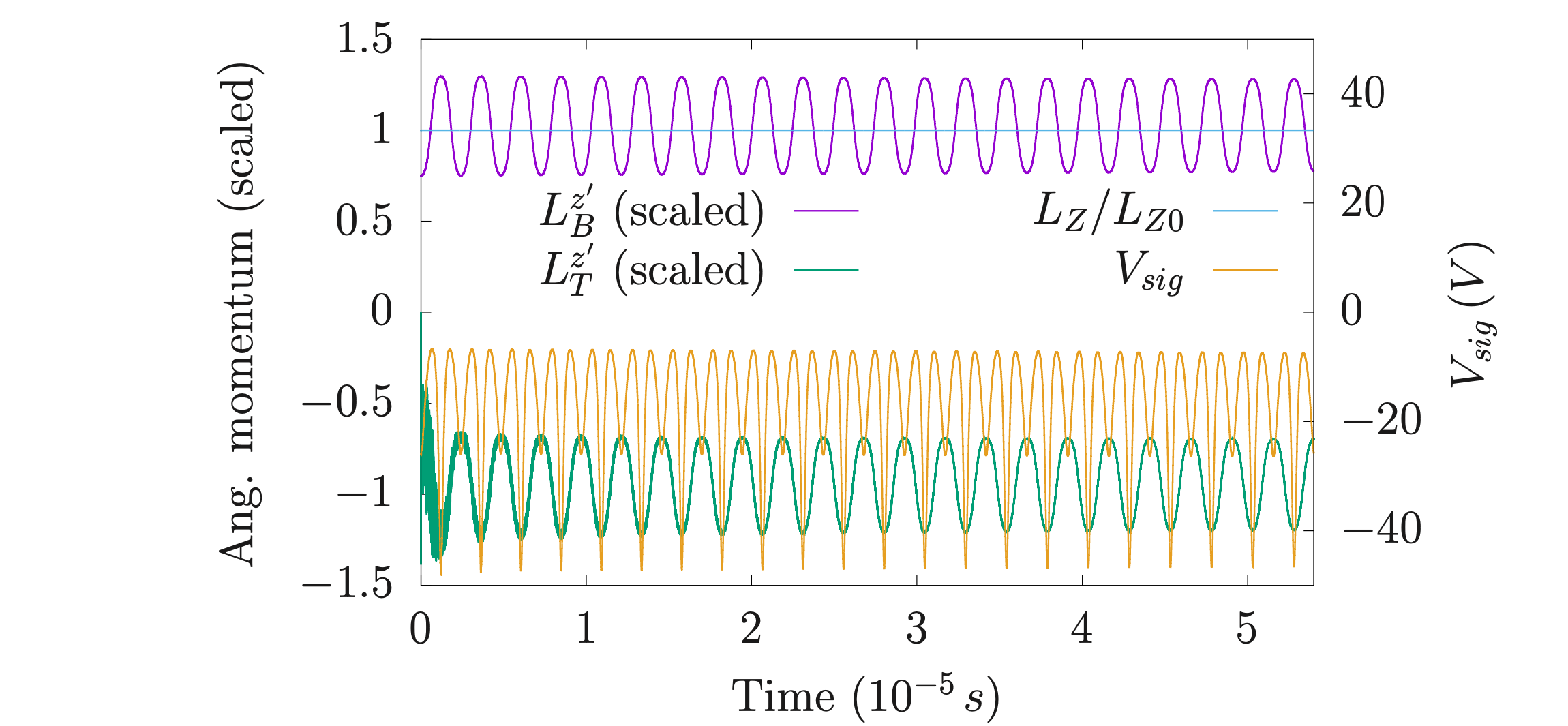}}
\caption{Validation of USO dynamics in the present toroidal numerical setup.
(a) Early-time 3D density ($n_e$) snapshots showing nonlinear restructuring of the initially uniform rectangular cloud into an elliptically enveloped profile. Frames are arranged in compact $(\rho,\zeta)$ form with dotted separators.
(b) Late-time $n_e$ profiles along the steady USO, with the c.o.m.\ trajectory overlaid.
(c) Normalized energy components ($T_e$--kinetic, $\Phi_E$--electrostatic potential, and $E_e$--total) and particle number $N_e$, showing particle and energy conservation over many diocotron periods. $E_0$ and $N_{e0}$ are the initial values of $E_e$ and $N_e$, respectively.
(d) Initial-value-normalized toroidal angular momentum $L_Z/L_{Z0}$, phase-locked oscillations of the poloidal angular-momentum components $L^{z'}_T$ (kinetic) and $L^{z'}_B$ (magnetic), and double-peaked oscillations of the inner-wall probe signal $V_{\mathrm{sig}}$, characteristic of the toroidal $m=1$ mode.}
\label{bench}
\end{figure*}

Figure~\ref{bench} presents the validation of the unperturbed
toroidal $m=1$ dynamics in the present axisymmetric numerical
setup. Starting from the initially loaded cold, uniform-density
rectangular cloud, the plasma undergoes a short nonlinear
reorganization during the first $\sim1\,\mathrm{\mu s}$.
The initially sharp-edged density profile develops surface-wave
distortions [Fig.~\ref{bench}(a)(i--ii)], followed by
filamentation [Fig.~\ref{bench}(a)(iii--vi)] and subsequent
merger into an elliptically enveloped density distribution
[Fig.~\ref{bench}(a)(vii--x)]. Following this transient,
the cloud settles into a USO corresponding to the natural
toroidal $m=1$ diocotron motion.

The late-time structure of this state is shown in
Fig.~\ref{bench}(b), where density profiles sampled at
different orbital phases are plotted together with the
c.o.m.\ trajectory. The profiles remain coherent and
elliptically enveloped as the cloud orbits in the poloidal
plane. Two of the profiles [Fig.~\ref{bench}(b)(i,ii)]
lie close to the axial turning points, while the third
[Fig.~\ref{bench}(b)(iii)] lies along the downward leg
of the orbit, illustrating the predominantly axial extent
of the orbital motion and its displacement toward the
inner radial wall.

Figures~\ref{bench}(c,d) demonstrate the conservation
properties of the unperturbed system. Over approximately
22 diocotron periods, the total energy $E_e$ and particle
number $N_e$ remain conserved to high accuracy, while
the electrostatic potential and kinetic energies, $\Phi_E$
and $T_e$, undergo regular out-of-phase oscillations.
Figure~\ref{bench}(d) shows the conservation of toroidal
angular momentum $L_Z$, alongside periodic oscillations
of the poloidal angular-momentum components and the
characteristic double-peaked waveform of the inner-wall
probe signal $V_{\mathrm{sig}}$.

The two negative peaks of $V_{\mathrm{sig}}$ correspond
to the passages of the cloud near the inner-wall probe
during the two legs of the orbit. The larger negative peak
occurs when the cloud passes closest to the inner wall
during its upward motion, between frames (i) and (ii)
of Fig.~\ref{bench}(b), whereas the smaller negative peak
occurs during its downward passage near frame (iii).
These passages are associated with maximum and minimum
compression of the cloud under the $1/R$ variation of the
toroidal magnetic field. The electrostatic potential
energy $\Phi_E$ reaches its minimum when the cloud is
closest to the inner wall and its maximum when the cloud
is farther away, while $T_e$ varies oppositely. This phase
relation suggests that the image-charge interaction with
the inner wall dominates the orbital variation of $\Phi_E$
over the outer-wall contribution and the internal
electrostatic energy variation associated with cloud
compression and expansion. The observed energy exchange
is thus consistent with the inward-displaced USO
characteristic of toroidal electron plasmas
\cite{Khamaru2021-qs,Avinash1991-yk}.

For the angular-momentum diagnostics in the poloidal plane,
we introduce a local $(x',y',z')$ coordinate system with
$x'=R$, $y'=Z$, and $z'$ directed along
$-\hat{\boldsymbol{\phi}}$. The kinetic component of the
poloidal angular momentum is evaluated as
\begin{equation}
L^{z'}_T =
\sum_i m_c
\left[
(x'_i-x'_c)v_{y',i}
-
(y'_i-y'_c)v_{x',i}
\right],
\end{equation}
where $(x'_c,y'_c)=(R_c,Z_c)$ denotes the geometric midpoint
of the poloidal cross-section, $m_c$ is the
computational-particle mass, and $v_{x'}=v_R$ and
$v_{y'}=v_Z$. The summation extends over all computational
particles. With this convention, $L^{z'}_T$ becomes most
negative during maximum compression, reflecting enhanced
clockwise motion of the cloud [Fig.~\ref{bench}(d)].

For the magnetic contribution, we adopt the gauge
\begin{equation}
A_{y'}=-B_0R_0\ln\left(\frac{x'}{R_{\mathrm{out}}}\right),
\end{equation}
\rev{where $B_0=B_\phi(R_0)$ is the toroidal magnetic field
at an arbitrary reference radius $R_0$, such that
$B_\phi(R)R=B_0R_0$, and $R_{\mathrm{out}}$ is the outer
radial boundary, at which $A_{y'}=0$ in the chosen gauge.}
The corresponding magnetic angular-momentum
component is
\begin{equation}
L^{z'}_B =
-q_cB_0R_0
\sum_i (x'_i-x'_c)
\ln\left(\frac{x'_i}{R_{\mathrm{out}}}\right),
\end{equation}
where $q_c$ is the computational-particle charge.
For the present inward-displaced electron cloud,
$q_c<0$, $x'_i<x'_c$, and
$\ln(x'_i/R_{\mathrm{out}})<0$, rendering $L^{z'}_B$
positive in the chosen gauge. As the cloud moves inward,
both $|x'_i-x'_c|$ and $|\ln(x'_i/R_{\mathrm{out}})|$
increase, resulting in an increase in $L^{z'}_B$.
The opposite occurs during its outward motion, consistent
with the oscillations observed in Fig.~\ref{bench}(d).

Together, the coherent post-transient orbital motion,
characteristic double-peaked wall-probe signal,
conservation of total energy, particle number, and
toroidal angular momentum, and phase-related oscillations
of the energy and poloidal angular-momentum components
reproduce established signatures of unperturbed toroidal
$m=1$ diocotron dynamics. These results establish the
numerical baseline for the driven and hysteretic orbital
states investigated in the preceding sections.



\bibliography{hyst}

\end{document}